\documentclass[conference]{IEEEtran}
\IEEEoverridecommandlockouts

\usepackage{cite}
\usepackage{amsmath,amssymb,amsfonts}
\usepackage{xspace}
\usepackage{graphicx}
\usepackage{textcomp}
\usepackage[table]{xcolor}
\usepackage{booktabs,multirow,array,url,tabularx}
\definecolor{bestgreen}{HTML}{DDE9B2}
\definecolor{secondblue}{HTML}{DCE6F1}
\definecolor{oraclered}{HTML}{FDC1C1}
\definecolor{Gray}{gray}{0.9}
\definecolor{ExtraPassColor}{HTML}{245A81}
\newcommand{\extrapass}[1]{\textcolor{ExtraPassColor}{\textit{#1}}}
\newcommand{\SystemName}{\textsc{IRCompass}\xspace}
\newcommand\cparagraph[1]{\vspace{1.5mm} \noindent \textbf{#1}\xspace}

\def\BibTeX{{\rm B\kern-.05em{\sc i\kern-.025em b}\kern-.08em
    T\kern-.1667em\lower.7ex\hbox{E}\kern-.125emX}}
\begin{document}

\title{\SystemName: LLVM Pass Optimization through
Hierarchical Agents and IR Reanalysis}

\author{
\IEEEauthorblockN{
XuChen Yang\IEEEauthorrefmark{1},
Zepeng Li\IEEEauthorrefmark{1},
Jie Ren\IEEEauthorrefmark{1},
Feng Tian\IEEEauthorrefmark{1},
Zhiqiang Li\IEEEauthorrefmark{1},
Zhanyong Tang\IEEEauthorrefmark{2},
Zheng Wang\IEEEauthorrefmark{3}
}
\IEEEauthorblockA{
\IEEEauthorrefmark{1}Shaanxi Normal University, China\\
\IEEEauthorrefmark{2}Northwest University, China\\
\IEEEauthorrefmark{3}University of Leeds, United Kingdom\\
renjie@snnu.edu.cn
}
}

\maketitle

\begin{abstract}
Selecting effective compiler pass pipelines can improve
performance beyond standard optimization levels. 
However,
existing approaches leave LLVM's hierarchical scope choices implicit when searching over
flat pass sequences and may miss opportunities that transformations
at one LLVM scope expose at another.
We present \SystemName, a hierarchical multi-agent framework that
uses general purpose large language models (LLMs) to synthesize LLVM pass pipelines
without task-specific training.
\SystemName selects relevant compiler analyses and combines their
results with a knowledge base of pass semantics, dependencies, and
legal scopes to guide optimization. A global planner coordinates
Module, CGSCC, Function, and Loop agents, whose proposals are
composed and validated under LLVM's New Pass Manager.
After evaluating candidates on the target hardware, \SystemName
reanalyzes the retained transformed IR and combines the updated
compiler evidence with measured outcomes to revise subsequent
scope and pass choices. This allows the search to revisit
optimization opportunities exposed by earlier transformations.
We implement \SystemName using LLVM and evaluate it on an x86-64
workstation and an embedded ARM64 device. Among the evaluated
methods, \SystemName achieves
the highest geometric-mean speedups over LLVM \texttt{-O3} of
1.091$\times$ on x86-64 and 1.085$\times$ on ARM64.
\end{abstract}

\section{Introduction}
\label{sec:introduction}

Modern compilers provide hundreds of transformation passes,
including function inlining, loop unrolling, and
vectorization~\cite{lattner2004llvm,zhao2025leveraging}.
Standard optimization levels such as \texttt{-O3} organize these
passes into predefined pipelines designed to perform well across
diverse programs. However, the effectiveness of a given pipeline
varies with program structure and target
hardware~\cite{ashouri2018survey,ansel2014opentuner}.
Customizing pass selection and ordering for individual programs
and target platforms can improve performance over
standard optimization levels. 

Constructing an effective pass pipeline is challenging due to
the size and structure of the optimization space. Selecting,
ordering, repeating, and parameterizing passes creates a
combinatorial search problem. Moreover, the effectiveness of
a pass depends on the intermediate representation (IR) produced
by preceding transformations, which may expose or eliminate
opportunities for subsequent
optimizations~\cite{zhao2025leveraging,qiu2026intopt}.
In LLVM's New Pass Manager (NPM), transformation passes operate
at different scopes (Module, CGSCC, Function, and Loop) and
must be composed according to scope-specific nesting and
analysis requirements~\cite{llvm_npm}.
Transformations at one scope may also alter the optimization
opportunities available at another. Effective pipeline
optimization therefore requires not only navigating a large
search space and ensuring legal pass composition, but also
coordinating transformations across scopes as the IR evolves.

Search-based autotuners address this problem using evolutionary
algorithms, reinforcement learning, and black-box
optimization~\cite{bennet2021nevergrad,park2022srtuner,
ren2023javascript,zhu2025pdcat}. Compiler feedback
can make this search more effective. For example,
CITROEN~\cite{zhao2025leveraging} uses pass-related compilation
statistics to model performance and guide Bayesian optimization.
These statistics help identify promising configurations, but do
not directly specify which additional compiler analyses to obtain
or how their results should guide the construction of the next
pipeline across NPM scopes.

Recent large language model (LLM) approaches offer another way
to incorporate program information into compiler
optimization~\cite{cummins2023large,cummins2025llm,
deng2025compilerdream,lin2025awarecompiler,gong2025tuning}.
Compiler-R1~\cite{pan2026compiler} trains LLM agents to interact
with the compiler through reinforcement learning, while
ECCO~\cite{pan2026ecco} uses an LLM strategist to guide genetic
search. AutoPass~\cite{li2026autopass} uses optimization remarks and
measured runtime to refine an initial \texttt{-O3} pipeline. Separately, Pan et al.~\cite{pan2025synergy} use a formal
grammar and structure-aware genetic operators to generate valid
nested NPM pipelines. Building on these advances, our work focuses
on selecting program-specific compiler analyses and using their
results to revise optimization decisions across NPM scopes as the
IR evolves.

We present \SystemName, a hierarchical multi-agent framework for
LLVM pass-pipeline synthesis. The core of \SystemName is that analyses of
the current transformed IR can guide both which passes to explore
and which optimization scopes to revisit. For example, simplifying
a function through scalar or loop transformations may change the
profitability of subsequent interprocedural optimization. An
analysis performed before these transformations may no longer
describe the opportunities available afterward. \SystemName selects relevant LLVM analyses and interprets their
results together with a knowledge base of pass semantics,
parameters, dependencies, and legal scopes. This provides compiler
evidence for optimization decisions without task-specific LLM
training.

\SystemName separates global planning from scope-specific pass
synthesis. A global planner identifies promising optimization
directions using compiler analyses, program characteristics,
target-platform information, and previous search outcomes.
Specialized agents select and parameterize passes at the Module,
CGSCC, Function, and Loop scopes. Their proposals are composed
into candidate pipelines and validated against NPM constraints
before compilation and evaluation on the platform.  After each round, it
reanalyzes the IR produced by the best pipeline found so far.
These analyses, together with recorded gains, regressions, and
validation failures, guide which passes to try and which scopes
to revisit next.

We implement \SystemName using LLVM 17.0.6~\cite{llvm17} and
evaluate it on an x86-64 workstation and an embedded ARM64 device.
We compare against
Nevergrad~\cite{bennet2021nevergrad}, and
CITROEN~\cite{zhao2025leveraging}. 
Across 70 programs from four benchmark suites,
\SystemName achieves the highest geometric-
mean speedups over LLVM -O3 of 1.091$\times$ on x86-64 and 1.085$\times$
on ARM64 among the evaluated methods.
This paper makes the following two contributions:
\begin{itemize}
\item It introduces \SystemName, to our knowledge the
    first hierarchical multi-agent framework that aligns
    off-the-shelf LLM reasoning with LLVM's NPM scopes to construct validated NPM pipelines
    without task-specific training.
      \item It introduces a search
mechanism that combines analyses of the current IR,
pass knowledge, and execution feedback to determine
which NPM scopes to optimize and which passes to apply
next as the IR evolves.

\end{itemize}

\begin{table}[t]
\centering

\footnotesize
\setlength{\tabcolsep}{5pt}
    \caption{Runtime speedups of binaries compiled using the
    final selected pipelines on \textsc{Pathfinder},
    normalized to LLVM \texttt{-O3} on x86-64.
    All methods use a 30-minute search budget.
    \SystemName completes five optimization rounds.}
 	\vspace{-2mm}
\begin{tabular}{lcc}
\toprule
\textbf{Method} &
\textbf{Budget} &
\textbf{Speedup} \\
\midrule
Nevergrad   & 30 min & 1.0054$\times$ \\
CITROEN     & 30 min & 1.0761$\times$ \\
\rowcolor{green!12}
\textbf{\SystemName}& \textbf{5 rounds / 30 min} & \textbf{1.1360$\times$} \\
\bottomrule
\end{tabular}
 	\vspace{-6mm}

\label{tab:motivation_pathfinder}
\end{table}

 	\vspace{-1mm}
\section{Background and Motivation}
\subsection{Problem Scope}
\label{sec:problem_scope}

We study offline, program-specific optimization of LLVM pass
pipelines, starting from IR generated by Clang at \texttt{-O0}.
We disable the \texttt{optnone} and \texttt{noinline} attributes
to allow subsequent optimization and inlining. Our goal is to reduce the execution time of the
resulting binary on a target platform within a
bounded tuning budget.
We use LLVM \texttt{-O3} as the performance reference.
The search covers the selection, ordering, repetition, and
parameterization of existing LLVM transformation passes. Prior work guides this search with compilation
statistics~\cite{zhao2025leveraging}, pipeline
grammars~\cite{pan2025synergy}, or trained
agents~\cite{pan2026ecco,pan2026compiler}. Our focus is on coordinating pipeline synthesis across NPM
scopes as the IR evolves. \SystemName uses LLM agents to
select and parameterize passes within individual scopes,
guided by program-specific LLVM analyses and structured
pass knowledge. Reanalysis of the retained transformed IR,
together with measured outcomes, informs subsequent scope
and pass choices. This connects hierarchical pipeline
synthesis to the current program state without requiring
task-specific LLM training.

\begin{figure}[t!]
    \centering
    \includegraphics[width=0.45\textwidth]{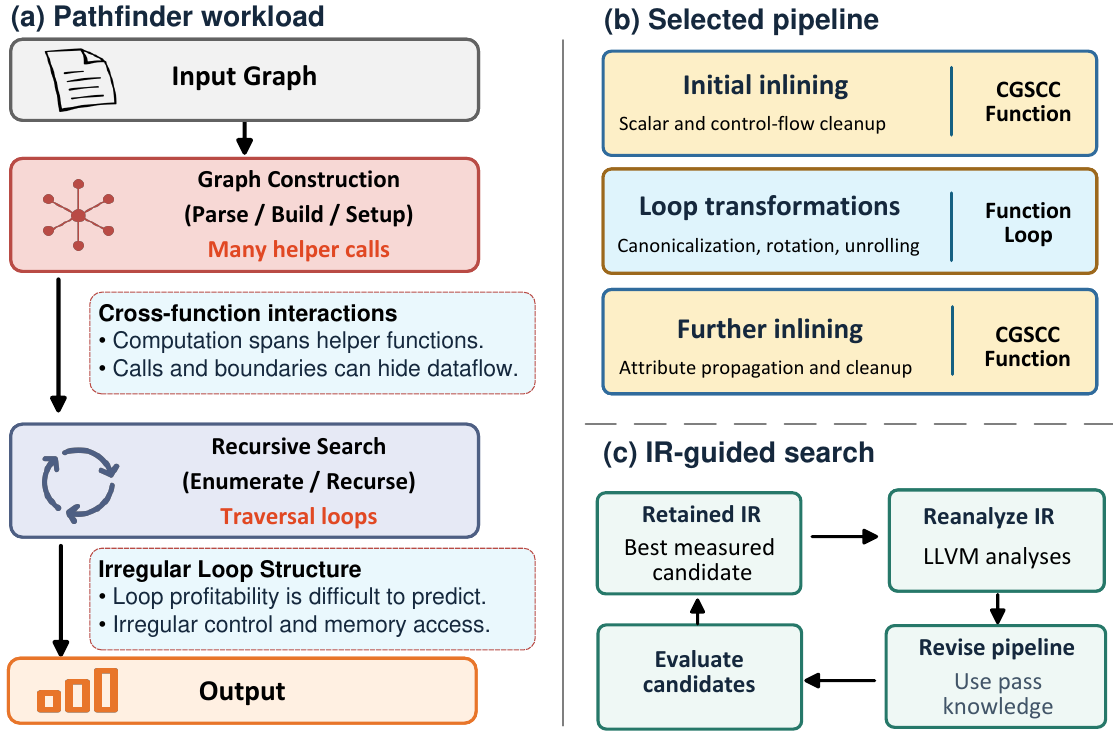}
    \vspace{-2mm}
    \caption{Motivating example on \textsc{Pathfinder}. During search, \SystemName
    reanalyzes the retained transformed IR to guide subsequent
    scope and pass choices.}
    \label{fig:moti}
    \vspace{-5mm}
\end{figure}

\begin{figure*}[t!]
	\begin{center}
		\includegraphics[width=0.86\textwidth]{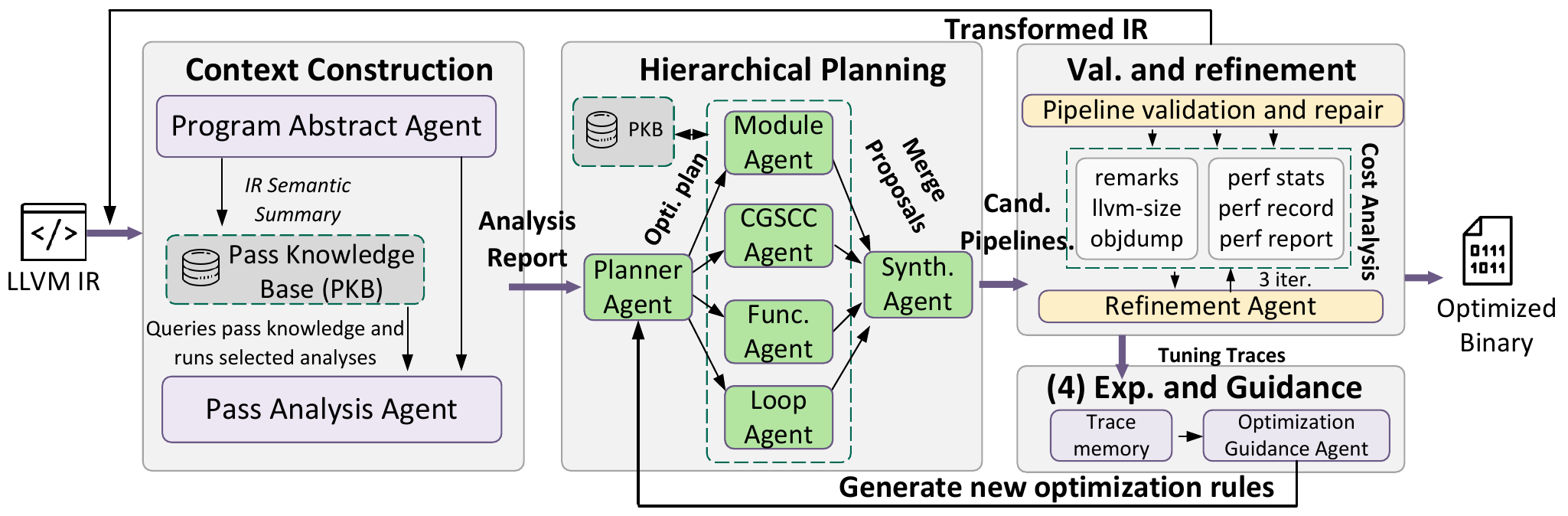}
	\end{center}
 	\vspace{-4mm}
	\caption{The Overview of \SystemName.}
	 \vspace{-7mm}
	\label{fig:overview}
\end{figure*}

\vspace{-1mm}
\subsection{Motivation}
\label{sec:motivation}
\vspace{-1mm}

We use Mantevo's \textsc{PathFinder} from the LLVM test
suite~\cite{llvmTestSuiteGuide} as our motivating example.
\textsc{Pathfinder} constructs an adjacency-list graph and
performs recursive path search over labeled nodes. Its
traversal repeatedly invokes small helper functions for
visited-node checks and path-stack operations, combining
frequent function calls with loops and irregular control flow.
This workload presents two connected optimization challenges.
First, useful transformations span multiple LLVM scopes.
Inlining exposes helper-function bodies to scalar and
control-flow simplification, while loops in the traversal
code provide opportunities for loop transformations.
These passes must be composed under the scope and nesting
constraints of LLVM's NPM.
Second, transformations at one scope can change the
opportunities available at another. Scalar and loop
transformations may reshape function bodies and calling
contexts, making interprocedural optimization worth
reconsidering. Pipeline synthesis involves
deciding both which passes to apply and when to revisit
an optimization scope.

Figure~\ref{fig:moti} illustrates the optimization pattern
discovered by \SystemName. The selected pipeline begins
with interprocedural transformations and lightweight
inlining, followed by function-level scalar and control-flow
cleanup. It then applies loop canonicalization, rotation,
and unrolling before revisiting interprocedural optimization
through attribute propagation, further inlining, and cleanup.
This \emph{inline--loop--inline} pattern illustrates how
optimization can return to a previously explored scope
after intervening transformations have changed the IR.

Table~\ref{tab:motivation_pathfinder} compares the runtime speedups of
the three methods' final binaries relative to the LLVM \texttt{-O3} binary. Nevergrad and CITROEN search the
76 transformation passes in CITROEN's original
configuration~\cite{zhao2025leveraging}, while \SystemName
uses the 148-pass space described in
Section~\ref{sec:passspace}. Each baseline receives a
30-minute wall-clock budget, matching \SystemName's
end-to-end search time for five rounds on \textsc{Pathfinder}.
Final binaries are measured independently after selection,
following Section~\ref{sec:metrics}.
Under these settings, \SystemName achieves a
1.1360$\times$ speedup over LLVM \texttt{-O3}, compared with
1.0054$\times$ for Nevergrad and 1.0761$\times$ for CITROEN.

The key insight is to make scope selection responsive to
changes in the IR. After each round, \SystemName reanalyzes
the retained transformed IR and combines this evidence with
measured outcomes and pass knowledge to decide which scopes
to revisit and which transformations to explore next.
NPM constraints govern legal pipeline composition, while
the updated evidence guides the search toward opportunities
in the current program state.

\vspace{-2mm}
\section{Overview}
\vspace{-1mm}
\label{sec:overview}
Figure~\ref{fig:overview} presents an overview of \SystemName.
The core part is the Hierarchical Planning module.
A global planner coordinates scope-specific agents to select
and parameterize passes across NPM scopes, guided by
program-specific LLVM analyses and a knowledge base of pass
semantics, legal scopes, and dependencies. Candidate pipelines
are validated, and their compiled binaries are evaluated on
the target platform. Between rounds, \SystemName reanalyzes
the retained transformed IR and combines the resulting
evidence with measured outcomes to revise scope and pass
choices as optimization opportunities change. This connects
the current program state to explicit decisions about which
scopes and transformations to explore next and allows the search to revisit
earlier optimization directions when subsequent transformations
expose new opportunities. The process
requires no task-specific LLM training and returns the best
validated pipeline found within the tuning budget.

\section{Context Construction}
\label{sec:context}

\begin{figure*}[t]
	\begin{center}
     \includegraphics[width=\textwidth]{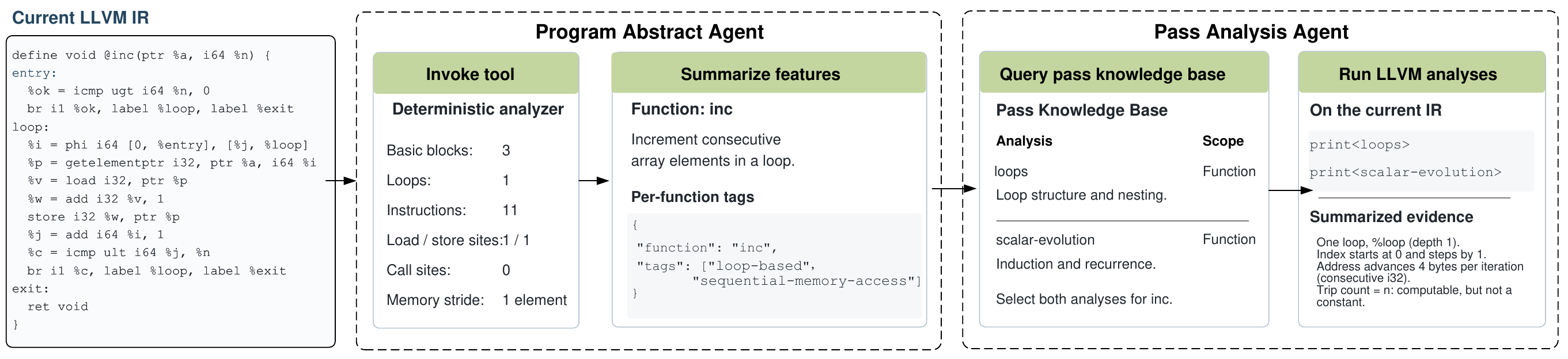}
    	\end{center}
        \vspace{-3mm}
    \caption{Context construction. The Program Abstract Agent
    invokes a deterministic analyzer and summarizes IR features
    into per-function tags. Guided by these tags and the Pass
    Knowledge Base, the Pass Analysis Agent selects and executes
    LLVM analyses, then summarizes their results together with
    the corresponding IR structures and operations.}
    \vspace{-6mm}
    \label{fig:context_agent}
\end{figure*}

This module extracts evidence from the current IR to construct a compact optimization
context for hierarchical planning. Figure~\ref{fig:context_agent} illustrates the context construction
workflow using an example LLVM IR fragment. At first, the \emph{Program Abstract Agent} invokes a deterministic analyzer
to extract call-graph, control-flow, loop, instruction, and
memory-access features from the input LLVM IR. 
Then, the agent summarizes these features into per-function tags,
such as loop-intensive, branch-heavy, call-centric,
memory-irregular, and vectorization-prone.
Guided by these tags, the \emph{Pass Analysis Agent} selects
relevant LLVM analysis passes from the Pass Knowledge Base (Table~\ref{tab:passforge_passes} and~\ref{tab:passforge_analyses} list the passes used in this work)
and invokes LLVM tools to execute them on the current IR.
The knowledge base records pass names, semantics, legal
scopes, parameters, dependencies, and known interactions,
providing compiler knowledge for analysis selection and
subsequent transformation choices. For example,
loop-intensive tags may lead the agent to select Scalar
Evolution and dependence analysis to characterize loop
behavior and memory dependencies. The agent interprets the
analysis results together with the corresponding IR structures
and operations, producing a natural-language summary of the
resulting evidence. 
The module outputs a structured JSON context containing
per-function tags, LLVM analysis results and their
natural-language summaries for the
Planner and hierarchy agents. Rebuilding this context from
the retained transformed IR between rounds allows subsequent
planning to account for opportunities exposed or removed
by earlier transformations.

\section{Hierarchical Optimization Planning}
\label{sec:planning}
\begin{figure}[t]
    \centering
    \includegraphics[width=0.5\textwidth]{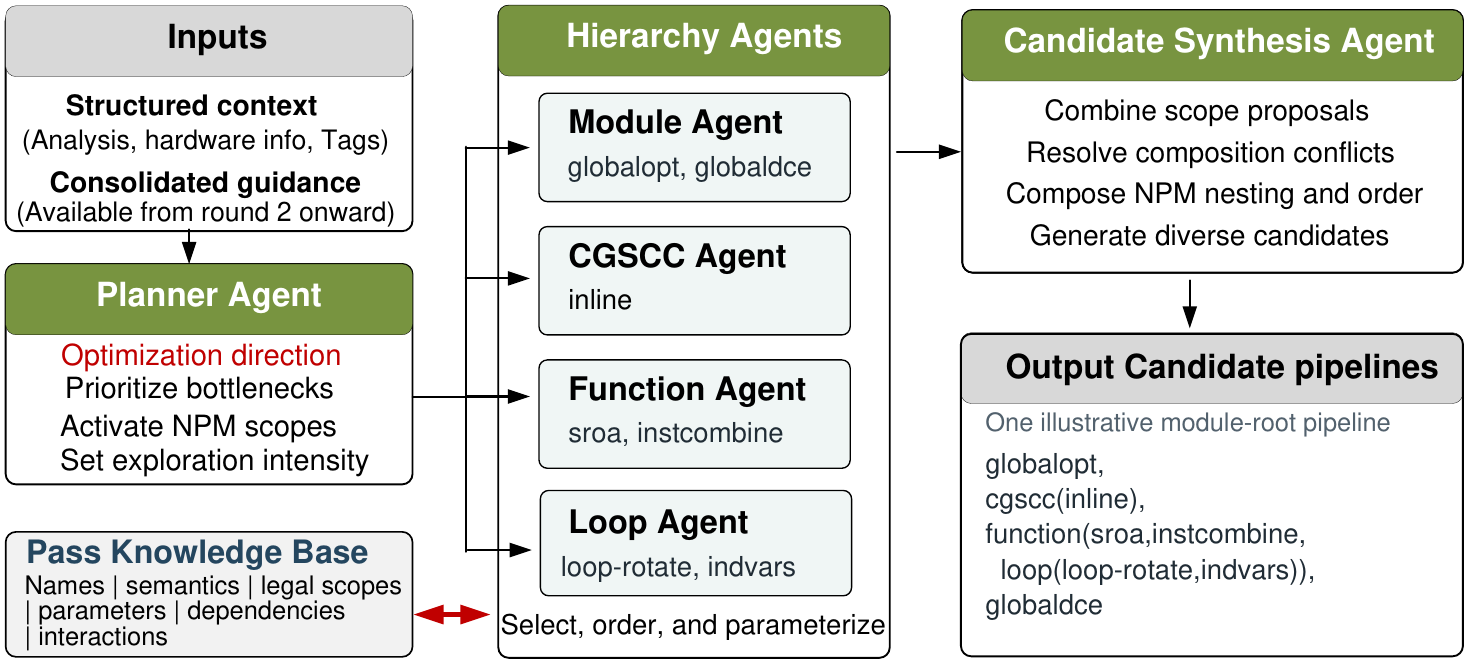}
    \caption{Hierarchical optimization planning.
    The Planner Agent defines a global optimization strategy
    from the structured context and prior search guidance.
    Four scope-specific agents use the Pass Knowledge Base
    to select, order, and parameterize passes.
    The Candidate Synthesis Agent combines their proposals
    into nested NPM pipelines for downstream validation
    and empirical evaluation.}
    \label{fig:hierarchical_planning}
    \vspace{-5mm}
\end{figure}

Figure~\ref{fig:hierarchical_planning} illustrates the workflow
of hierarchical optimization planning.
This module converts the structured context and consolidated
guidance into candidate pass pipelines. The \emph{Planner Agent} uses program characteristics,
LLVM analysis results, hardware information, and prior
search outcomes (from the second round onward) to propose
alternative optimization strategies and assign coordinated
objectives to scope-specific agents.
The Planner delegates these strategies to four \emph{Hierarchy
Agents} aligned with LLVM's Module, CGSCC, Function, and Loop
scopes. Each agent selects, orders, and parameterizes passes
within its designated scope, using the Pass Knowledge Base
to account for pass semantics, legal scopes, and dependencies
while following the global optimization objective.
The \emph{Candidate Synthesis Agent} combines the scope-specific proposals into different, nested NPM pipelines for validation and runtime evaluation.
This decomposition organizes pass exploration by NPM scope
while preserving global coordination. Between rounds, the
Planner uses updated analysis evidence from the retained
transformed IR and consolidated search guidance to revise
the strategy and subsequent pipeline proposals.

\section{Candidate Validation and Empirical Refinement}
\label{sec:evaluation}
This module validates candidate pipelines, selects the
best-performing candidate for empirical refinement, and
returns the retained pipeline and its transformed IR to
the optimization loop. In this work, each round starts
with three candidate pipelines. The first round applies candidate pipelines to the original IR,
later rounds apply new fragments to the retained IR.
The \emph{Pipeline Validation Agent} checks pass names,
NPM scope placement and nesting, parameters, dependencies,
and adaptor configurations. For example, it ensures that
\texttt{licm} runs with MemorySSA enabled through
\texttt{loop-mssa(licm)}. It uses compiler diagnostics to repair
recoverable errors and rejects candidates that remain
invalid. Valid pipelines are compiled and subjected to
functional checks before runtime measurement.
These checks assess both pipeline construction validity
and the behavior of the resulting binaries on the
evaluated inputs.
The \emph{Refinement Agent} executes the binaries that
pass these checks and selects the candidate with the
lowest measured runtime as the starting point for
refinement. Guided by the Planner's optimization
direction, it combines runtime measurements, compiler
optimization remarks, and structural information to identify
further optimization opportunities. It then proposes
adjustments to pass parameters, repeated pass
applications, or combinations of transformations at
the prioritized scopes. Each refined candidate undergoes
the same validation, functional checks, and runtime
measurement. It replaces the current best candidate
only if it passes these checks and improves measured
performance. 
The module records candidate pipelines, evaluation
results, failures, and refinement traces in memory.
It retains the best-performing validated pipeline
and returns its transformed IR to Context Construction,
where updated analyses guide the next optimization round. 
After tuning, we compile the final binary from the retained
IR and perform additional differential testing.
For each tested program, we run the optimized binary and
its LLVM \texttt{-O3} counterpart on all supplied inputs
and compare their exit codes, standard output, and generated
files. For numerical outputs, we use absolute and relative
tolerances of $10^{-5}$ and $10^{-6}$, respectively.
These tests assess functional correctness and do not
influence pipeline selection or reported runtime speedups.

\section{Optimization Experience and Guidance}
\label{sec:memory}
This module stores evaluation and refinement traces in
trace memory for reuse across refinement rounds.
Each trace records the best candidate pipeline, compiler diagnostics,
runtime outcomes, structural changes,
together with the corresponding program state and target
platform.
The \emph{Optimization Guidance Agent} analyzes these traces
to distinguish invalid candidates, performance regressions,
successful optimization patterns. It converts this experience into validity
constraints and context-dependent search preferences for
the Planner and Hierarchy Agents. The guidance includes
avoiding previously identified invalid combinations,
reconsidering transformations associated with regressions,
reusing profitable pipeline fragments, and broadening
exploration when progress stalls. These preferences remain
tied to the conditions under which they were observed
and are revised as new evidence becomes available.
The Planner determines the global optimization strategy,
while the Hierarchy Agents select and compose passes using
the updated guidance. This feedback helps reduce repeated
failures and enables subsequent rounds to build on prior
search evidence.

\begin{table}[t]
\centering
\caption{LLVM transformation passes in IRCompass's
148-pass search space. Passes shared with CITROEN's
76-pass search space appear in black. Additional passes
appear in \extrapass{blue}.}
\vspace{-2mm}
\label{tab:passforge_passes}
\footnotesize
\begin{tabularx}{\columnwidth}{X}
\toprule
adce,
aggressive-instcombine,
alignment-from-assumptions,
\extrapass{always-inline},
\extrapass{annotation2metadata},
argpromotion,
\extrapass{assume-builder},
\extrapass{assume-simplify},
\extrapass{attributor-cgscc},
bdce,
break-crit-edges,
called-value-propagation,
callsite-splitting,
\extrapass{canon-freeze},
\extrapass{canonicalize-aliases},
cg-profile,
chr,
\extrapass{consthoist},
constmerge,
constraint-elimination,
coro-cleanup,
coro-early,
coro-elide,
coro-split,
correlated-propagation,
\extrapass{dce},
deadargelim,
\extrapass{dfa-jump-threading},
div-rem-pairs,
dse,
early-cse,
ee-instrument,
elim-avail-extern,
\extrapass{fix-irreducible},
\extrapass{flattencfg},
float2int,
forceattrs,
function-attrs,
globaldce,
globalopt,
\extrapass{globalsplit},
\extrapass{guard-widening},
gvn,
\extrapass{gvn-hoist},
\extrapass{gvn-sink},
\extrapass{hardware-loops},
\extrapass{hotcoldsplit},
indvars,
\extrapass{infer-address-spaces},
inferattrs,
inject-tli-mappings,
inline,
\extrapass{inliner-wrapper},
\extrapass{inliner-wrapper-no-mandatory-first},
instcombine,
instsimplify,
ipsccp,
\extrapass{irce},
\extrapass{iroutliner},
jump-threading,
\extrapass{lcssa},
libcalls-shrinkwrap,
licm,
\extrapass{lnicm},
\extrapass{load-store-vectorizer},
loop-data-prefetch,
loop-deletion,
loop-distribute,
\extrapass{loop-flatten},
loop-fusion,
loop-idiom,
loop-instsimplify,
loop-interchange,
loop-load-elim,
\extrapass{loop-predication},
\extrapass{loop-reduce},
\extrapass{loop-reroll},
loop-rotate,
\extrapass{loop-simplify},
loop-simplifycfg,
loop-sink,
loop-unroll,
loop-unroll-and-jam,
loop-unroll-full,
loop-vectorize,
\extrapass{loop-versioning},
\extrapass{loop-versioning-licm},
lower-constant-intrinsics,
lower-expect,
\extrapass{lower-global-dtors},
\extrapass{lower-guard-intrinsic},
\extrapass{lower-ifunc},
\extrapass{lower-matrix-intrinsics},
\extrapass{lower-widenable-condition},
\extrapass{loweratomic},
lowerinvoke,
\extrapass{lowerswitch},
\extrapass{lowertypetests},
\extrapass{make-guards-explicit},
mem2reg,
memcpyopt,
\extrapass{mergefunc},
\extrapass{mergeicmps},
\extrapass{mergereturn},
mldst-motion,
\extrapass{module-inline},
move-auto-init,
\extrapass{name-anon-globals},
\extrapass{nary-reassociate},
\extrapass{newgvn},
\extrapass{objc-arc},
\extrapass{objc-arc-apelim},
\extrapass{objc-arc-contract},
\extrapass{objc-arc-expand},
openmp-opt,
openmp-opt-cgscc,
\extrapass{openmp-opt-postlink},
\extrapass{partial-inliner},
\extrapass{partially-inline-libcalls},
\extrapass{pgo-icall-prom},
\extrapass{pgo-memop-opt},
\extrapass{place-safepoints},
reassociate,
\extrapass{redundant-dbg-inst-elim},
\extrapass{reg2mem},
rel-lookup-table-converter,
\extrapass{rewrite-statepoints-for-gc},
rewrite-symbols,
rpo-function-attrs,
\extrapass{scalarize-masked-mem-intrin},
\extrapass{scalarizer},
\extrapass{scc-oz-module-inliner},
sccp,
\extrapass{separate-const-offset-from-gep},
simple-loop-unswitch,
simplifycfg,
sink,
slp-vectorizer,
\extrapass{slsr},
speculative-execution,
sroa,
\extrapass{strip-gc-relocates},
\extrapass{synthetic-counts-propagation},
tailcallelim,
\extrapass{tlshoist},
\extrapass{typepromotion},
vector-combine,
\extrapass{wholeprogramdevirt}
\\
\bottomrule
\end{tabularx}
\vspace{-1mm}
\end{table}
\section{Evaluation Setup}
\label{sec:setup}

\subsection{Hardware and Software Environment}
\label{sec:environment}

We evaluate \SystemName on two platforms: an x86-64
workstation equipped with an Intel Core i9-11900K and
running Ubuntu 20.04 LTS, and an ARM64 edge device
(Raspberry Pi 5 with Cortex-A76 cores) running Debian
GNU/Linux 12. To ensure stable timing, we disable dynamic frequency scaling (Turbo Boost) on the server platform. On both platforms, we pin each benchmark to the fixed core 0,
set the CPU frequency governor to \texttt{performance}, and
configure the CPU to the highest
frequency. For ARM64, we use a heatsink and fan to dissipate heat during
sustained execution, with the same cooling configuration for
all methods, and no thermal throttling is detected
during the reported runs. 
We use LLVM 17.0.6 with the New Pass Manager (NPM). All LLM-based agents in \SystemName use GLM-5.2~\cite{zai2026glm52} with deep reasoning disabled to maintain a consistent inference configuration across experiments.

\subsection{Compiler Search Space}
\label{sec:passspace}
The Pass Knowledge Base contains 177 LLVM 17 passes, including 148
transformation passes (table~\ref{tab:passforge_passes} lists the details) and 29 analysis passes (table~\ref{tab:passforge_analyses} lists the details) . The transformation passes
form \SystemName's optimization search space, while the analysis passes
provide program-specific compiler evidence without modifying the IR.
For each pass, the knowledge base records its name, semantics, legal
NPM scope, parameters, dependencies, required analyses, and known
interactions. For a fair comparison, Nevergrad and CITROEN both use the 76
transformation passes from CITROEN's original
configuration~\cite{zhao2025leveraging}. This preserves the baseline's
intended search space. \SystemName explores the broader set of 148 transformation passes,
using program-specific analyses and pass knowledge to guide pass
selection and composition across NPM scopes.

\begin{table}[t]
\centering
\caption{LLVM analysis passes in the analysis knowledge
base of IRCompass (29 passes).}
\vspace{-2mm}
\label{tab:passforge_analyses}
\footnotesize
\begin{tabularx}{\columnwidth}{X}
\toprule
callgraph, globals-aa, inline-advisor, ir-similarity,
lcg, profile-summary, stack-safety,
aa, access-info, assumptions, block-freq, branch-prob,
cycles, da, demanded-bits, domfrontier, domtree,
func-properties, inliner-size-estimator, loops,
memoryssa, phi-values, postdomtree, regions,
scalar-evolution, stack-safety-local, uniformity,
ddg, iv-users \\
\bottomrule
\end{tabularx}
\vspace{-5mm}
\end{table}

\begin{table}[t]
\centering
\footnotesize
\caption{Benchmark suites used in the evaluation.}
\label{tab:benchmarks}
\vspace{-2mm}
\setlength{\tabcolsep}{4pt}
\renewcommand{\arraystretch}{1.08}

\begin{tabular}{lcl}
\toprule
\textbf{Suite} & \textbf{\#} & \textbf{Workload Characteristics} \\
\midrule
cBench~\cite{Fur2009}          & 31 & General-purpose applications  \\
PolyBench~\cite{Pouchet2012PolyBenchC}        & 28 & Loop-intensive numerical kernels \\
Ptrdist~\cite{austin1995ptrdist}         & 5  & Complex pointer and memory behavior  \\
Trimaran~\cite{chakrapani2004trimaran}        & 6  & Cryptographic and network-processing tasks  \\

\bottomrule
\vspace{-9mm}
\end{tabular}

\end{table}

\subsection{Benchmarks}
\label{sec:benchmarks}

We evaluate \SystemName on four typical benchmark suites comprising 70 programs in total. As summarized in Table~\ref{tab:benchmarks}, the workloads cover general-purpose applications, numerical kernels, scientific computing, pointer-intensive programs, and cryptographic or network-processing tasks.

\subsection{Competing Baselines}
\label{sec:baselines}

We compare \SystemName with two representative compiler-optimization baselines. 
\textbf{Nevergrad} is a general-purpose black-box optimizer that searches compiler configurations using measured performance feedback, without explicitly modeling LLVM pass hierarchy or pass interactions. 
\textbf{CITROEN} is a compiler pass-ordering method that uses compiler-derived program statistics to guide sequence search. 
For a fair comparison, we limit \SystemName to five optimization iterations for each benchmark and record its wall-clock search time. 
The same per-program time budget is then assigned to Nevergrad and CITROEN. 
Thus, each search-based method receives the same available optimization time for each benchmark. 

\subsection{Measurement Protocol and Metrics}
\label{sec:metrics}

We use LLVM \texttt{-O3} as the reference baseline and report speedup as
$
\mathrm{Speedup}
=
\frac{T_{\texttt{-O3}}}{T_{\text{candidate}}},
$
where $T_{\texttt{-O3}}$ and $T_{\text{candidate}}$ are the mean runtimes of the corresponding binaries.
Each candidate pipeline is compiled into a separate binary and measured independently. On each platform, benchmark processes are pinned to the same designated CPU core. On ARM64, we pin each benchmark to the fixed Cortex-A76 core 0,
set the CPU frequency governor to \texttt{performance}, and
configure the CPU frequency limits to the highest  2.4GHz
frequency. We use a heatsink and fan to dissipate heat during
sustained execution, and no thermal throttling is detected
during the reported runs. Intel Turbo Boost is disabled on the x86 system, so its selected core runs at the highest available non-Turbo frequency. The same settings are applied to the \texttt{-O3} and candidate binaries.
Each binary undergoes three warm-up runs followed by five timed runs during the tuning process. After selecting the final pipeline, we independently remeasure both its binary and the \texttt{-O3} binary using five warm-up and twenty timed runs.

\section{Overall performance}
\label{sec:overall}
\subsection{Comparison with Baselines}
\label{sec:overall_performance}

Table~\ref{tab:overall_results} compares runtime
performance across 70 programs on x86-64 and ARM64.
\SystemName achieves the highest geometric-mean
speedup on both platforms: 1.091$\times$ on x86-64
and 1.085$\times$ on ARM64 relative to LLVM
\texttt{-O3}. 
\SystemName improves more programs over
\texttt{-O3}. On x86-64, it achieves 47 wins,
compared with 37 for CITROEN and 36 for Nevergrad,
while reducing losses to 13. On ARM64, it achieves
43 wins, compared with 38 and 37, respectively. Under the rollback rule, which replaces regressions
with \texttt{-O3}, \SystemName reaches
1.102$\times$ on x86-64 and 1.099$\times$ on ARM64.
Both remain above the strongest corresponding
baseline Nevergrad results, 1.063$\times$ and 1.072$\times$.

\begin{table}[t]
\centering
\caption{Runtime speedups relative to LLVM \texttt{-O3}.
GM denotes geometric mean; rollback (RB) replaces
regressions with \texttt{-O3}. Max., Min., and W/T/L
refer to raw speedups. Win/tie/loss uses thresholds
$>1.005$, $[0.995,1.005]$, and $<0.995$, respectively.}
\label{tab:overall_results}
\vspace{-2mm}
\footnotesize
\resizebox{\columnwidth}{!}{%
\begin{tabular}{@{}llccccc}
\toprule
\textbf{Arch.} &
\textbf{Method} &
\textbf{Raw GM} &
\textbf{RB GM} &
\textbf{Max.} &
\textbf{Min.} &
\textbf{W/T/L} \\
\midrule
\multirow{3}{*}{x86-64} & CITROEN
& 1.046 & 1.062 & 4.364 & 0.833 & 37/8/25 \\
& Nevergrad
& 1.035 & 1.063 & 4.340 & 0.679 & 36/9/25 \\
\rowcolor{green!12}
\cellcolor{white} & \textbf{\SystemName}
& \textbf{1.091}
& \textbf{1.102}
& \textbf{5.166}
& 0.852
& \textbf{47/10/13}
\\
\midrule
\multirow{3}{*}{ARM64} & CITROEN
& 1.051 & 1.060 & 3.470 & 0.757 & 38/22/10 \\
& Nevergrad
& 1.062 & 1.072 & 3.370 & 0.649 & 37/22/11 \\
\rowcolor{green!12}
\cellcolor{white} & \textbf{\SystemName}
& \textbf{1.085}
& \textbf{1.099}
& \textbf{8.694}
& 0.743
& \textbf{43/16/11}
\\
\bottomrule
\end{tabular}%
}
\vspace{-4mm}
\end{table}

\begin{figure}[t]
    \centering
    \includegraphics[width=0.35\textwidth]{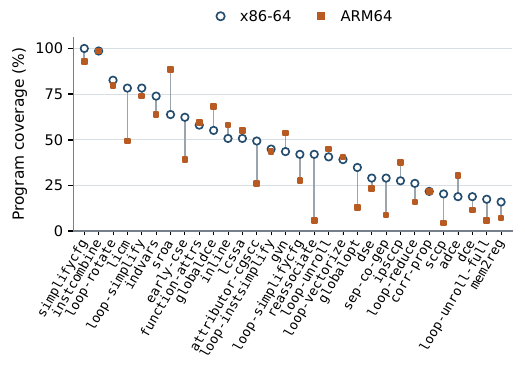}
    \vspace{-2mm}
\caption{Program coverage on x86-64 and ARM64 for
\SystemName's top 30 passes, ranked by x86-64 coverage.
The labels \texttt{sep-co-gep} and \texttt{corr-prop}
abbreviate \texttt{separate-const-offset-from-gep}
and \texttt{correlated-propagation}, respectively. Connecting lines highlight cross-platform differences.}
    \label{fig:pass_coverage}
    \vspace{-6mm}
\end{figure}
\begin{table}[t]
\centering
\caption{Top ten unordered pass triples per method, ranked by
program coverage (\%) across 70 x86-64 benchmarks. A triple
covers a program if each of its three passes changes the IR
at least once in the final pipeline.}
\label{tab:pass_combinations}
\footnotesize
\setlength{\tabcolsep}{2pt}
\renewcommand{\arraystretch}{1.04}
\begin{tabular}{@{}
  >{\ttfamily}l r @{\hspace{7pt}}
  >{\ttfamily}l r @{\hspace{7pt}}
  >{\ttfamily}l r @{}}
\toprule
\multicolumn{2}{c}{\textbf{\SystemName{}}} &
\multicolumn{2}{c}{\textbf{CITROEN}} &
\multicolumn{2}{c}{\textbf{Nevergrad}} \\
\cmidrule(lr){1-2}\cmidrule(lr){3-4}\cmidrule(lr){5-6}
IC,LR,SC   & 81.4 & IC,licm,SC    & 87.1 & licm,LR,SC   & 85.7 \\
IC,LS,SC   & 78.6 & licm,SC,sroa  & 87.1 & EC,LR,SC     & 82.9 \\
IC,licm,SC & 77.1 & EC,licm,SC    & 85.7 & EC,licm,LR   & 81.4 \\
IV,IC,SC   & 74.3 & licm,LR,SC    & 85.7 & IC,licm,LR   & 81.4 \\
licm,LR,SC & 74.3 & licm,SC,TCE   & 85.7 & IC,licm,SC   & 81.4 \\
IC,licm,LR & 72.9 & EC,IC,SC      & 81.4 & IC,LR,SC     & 81.4 \\
IV,IC,LR   & 70.0 & licm,sroa,TCE & 81.4 & LR,SC,TCE    & 81.4 \\
IV,IC,LS   & 70.0 & EC,IC,licm    & 80.0 & EC,licm,SC   & 80.0 \\
IV,LR,SC   & 70.0 & EC,LR,SC      & 80.0 & licm,LR,sroa & 80.0 \\
IV,LS,SC   & 70.0 & IC,licm,sroa  & 80.0 & licm,LR,TCE  & 80.0 \\
\bottomrule
\end{tabular}

\smallskip
\begin{minipage}{\columnwidth}
\scriptsize\raggedright
\textit{Pass key:}
IC = \texttt{instcombine};
SC = \texttt{simplifycfg};
LR = \texttt{loop-rotate};
LS = \texttt{loop-simplify};
IV = \texttt{indvars};
EC = \texttt{early-cse};
TCE = \texttt{tailcallelim}.
\end{minipage}
\vspace{-5mm}
\end{table}

\subsection{Pass-Usage and Pattern Analysis}
\label{sec:pass_usage}

We examine per-program pass coverage and unordered
three-pass co-occurrence to characterize the optimization
results. Figure~\ref{fig:pass_coverage} compares 30
transformation passes across x86-64 and ARM64, while
Table~\ref{tab:pass_combinations} compares selected
high-frequency combinations across methods on x86-64.
The cross-method comparison also reveals considerable
overlap. The combination of \texttt{instcombine},
\texttt{loop-rotate}, and \texttt{simplifycfg} has
81.4\% coverage for both \SystemName and Nevergrad.
Moreover, \texttt{licm}, \texttt{loop-rotate}, and
\texttt{simplifycfg} co-occur more frequently in both
baselines than in \SystemName.
Thus, these co-occurrence frequencies alone do not
explain the performance differences. Pass ordering,
repetition, parameterization, and NPM nesting remain
important properties that unordered combinations
do not capture. 
In \SystemName's top ten triples, \texttt{indvars}
appears in five and \texttt{loop-simplify} in three,
frequently together with \texttt{instcombine} and
\texttt{simplifycfg}. The baseline combinations
more frequently contain \texttt{licm}, which appears
in eight triples for CITROEN and seven for Nevergrad.
These patterns suggest that \SystemName gives greater
prominence to combinations that connect loop
normalization with instruction and control-flow
simplification.	A compiler-level explanation is that these passes
	address complementary properties of the IR.
\texttt{indvars} simplifies induction expressions
and loop-exit conditions, facilitating subsequent
loop analysis and transformation.
\texttt{loop-simplify} establishes canonical loop
structure, including preheaders and dedicated exits,
that supports transformations such as \texttt{licm}.
Meanwhile, \texttt{instcombine} and
\texttt{simplifycfg} simplify arithmetic and
control-flow structures. Their co-occurrence suggests
attention to both preparing the IR for optimization
and simplifying the structures affected by
transformations. The value of such preparation
depends on the surrounding pipeline and need not
appear as an immediate standalone speedup. The result shows that effective pipeline
planning should track the IR conditions that
enable transformations and revise related pass
choices as those conditions change.

\begin{figure}[t]
    \centering
   \includegraphics[width=0.32\textwidth]{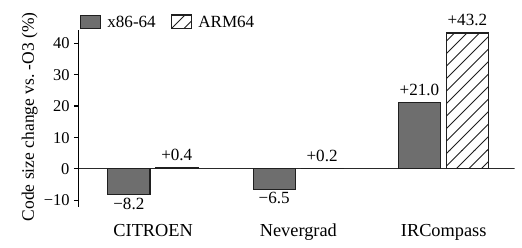}
\caption{Change in code size relative to LLVM \texttt{-O3},
computed from the geometric mean of per-program size ratios
across 70 benchmarks on each platform.}
    \label{fig:code_size}
    \vspace{-4mm}
\end{figure}

\subsection{Code Size}
\label{sec:code_size}
Figure~\ref{fig:code_size} reports geometric-mean code-size
ratios relative to LLVM \texttt{-O3} across 70 benchmarks.
\SystemName{} achieves the highest geometric-mean speedups
on both x86-64 ($1.091\times$) and ARM64 ($1.085\times$),
at the cost of increasing code size by 21.0\% and 43.2\%,
respectively. CITROEN and Nevergrad achieve smaller
speedups but reduce code size on x86-64 by 8.2\% and
6.5\%, respectively. On ARM64, both remain within
0.4\% of \texttt{-O3}. All three methods optimize runtime without imposing
code-size constraints. The observed differences may
therefore reflect their ability to identify profitable
combinations of transformations that increase code size,
such as function inlining and loop unrolling.
For example, on x86-64 cBench, \texttt{inline} modifies
the IR in 73.3\% of programs for \SystemName{}, compared
with 46.7\% for CITROEN and 36.7\% for Nevergrad.
By combining program-specific analyses with pass
knowledge, \SystemName{} may identify additional
opportunities where code duplication reduces execution
overhead and exposes further optimization opportunities. In future work, we will jointly optimize runtime and
code size to identify the fastest pipeline within a
specified code-size budget.

\begin{figure}[t]
    \centering
    \includegraphics[width=0.3\textwidth]{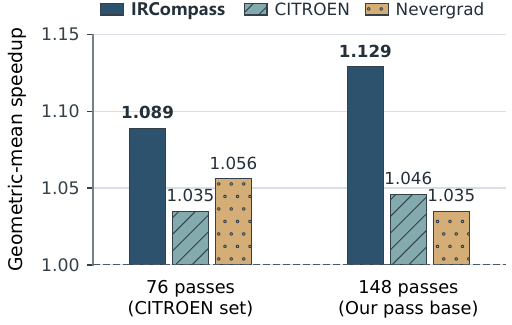}
    \vspace{-3mm}
    \caption{Geometric-mean speedups over LLVM
    \texttt{-O3} under two shared pass search spaces
    and the same search-time budget on x86-64 cBench.}
    \label{fig:search_space}
    \vspace{-5mm}
\end{figure}
\section{Further Analysis}
\subsection{Effect of the Pass Search Space}
\label{sec:search_space}

We compare \SystemName, CITROEN, and Nevergrad using
two shared candidate pass sets: the 148-pass set from
our Pass Knowledge Base and CITROEN's original 76-pass
set~\cite{zhao2025leveraging}. All methods are evaluated
on 31 x86-64 cBench programs under the same wall-clock
search budget. 
As shown in Figure~\ref{fig:search_space}, increasing
the pass set from 76 to 148 improves \SystemName's
geometric-mean speedup from 1.089$\times$ to
1.129$\times$.
CITROEN also improves, from 1.035$\times$ to
1.046$\times$. A larger pass catalog offers additional
transformations and combinations, providing opportunities
that these methods exploit within the fixed search budget.
However, Nevergrad's speedup decreases from
1.056$\times$ to 1.035$\times$. Expanding the search
space therefore does not guarantee better performance:
additional opportunities also increase the difficulty
of identifying profitable configurations within limited
time. CITROEN uses compilation statistics to guide
Bayesian optimization. Its improvement is consistent
with the value of compiler-derived evidence for guiding
exploration in a larger pass space.
\SystemName achieves the highest geometric-mean speedup
under both shared pass sets. It exceeds the strongest
baseline by 7.9\% in the 148-pass space and by 3.1\%
in the 76-pass space.

\begin{table}
\centering
\caption{Pipeline activity on
x86-64 cBench. Length counts pass entries, including
repetitions. Types counts distinct pass types.
Active counts IR-active types. Active (\%) is
the median per-program active fraction.}
\vspace{-2mm}
\label{tab:pass_activity}
\scriptsize
\setlength{\tabcolsep}{2.5pt}
\renewcommand{\arraystretch}{1.12}
\begin{tabular}{@{}llrrrr@{}}
\toprule
\textbf{Space} &
\textbf{Method} &
\textbf{Length} &
\textbf{Types} &
\textbf{Active} &
\textbf{Active (\%)} \\
\midrule

76 & CITROEN
& 98 & 57 & 23 & 44.0  \\

76 & Nevergrad
& 82 & 55 & 22 & 39.6 \\

76 & \SystemName
& 24 & 19 & 14 & 78.5 \\

\midrule

148 & CITROEN
& 100 & 74 & 26 & 31.4 \\

148 & Nevergrad
& 100 & 72 & 21 & 29  \\

148 & \SystemName
& 30 & 24 & 18 & 76.1 \\

\bottomrule
\vspace{-9mm}
\end{tabular}
\end{table}

We examine how expanding the search space changes pipeline
composition and pass activity on x86-64 cBench. Each final
pipeline is replayed from the original input IR using LLVM
17.0.6's \texttt{opt}, preserving accepted stage boundaries.
\texttt{-debug-pass-manager} records pass invocations, while
\texttt{-print-changed} identifies IR changes.
A pass type is \emph{IR-active} if it is explicitly listed
in the pipeline and at least one invocation changes the IR.
The active fraction is the number of IR-active types divided
by the number of distinct explicitly listed pass types.
We report the median of these per-program fractions.
Table~\ref{tab:pass_activity} shows that \SystemName
constructs substantially shorter pipelines while
maintaining a higher active fraction. In the
148-pass space, its median pipeline length is 30,
compared with 100 for both baselines. 
Moving from 76 to 148 passes
increases \SystemName's median number of active
pass types from 14 to 18, while its active
fraction decreases by only 2.4\%.
The corresponding decreases is 12.6\% for
CITROEN and 10.6\% for Nevergrad.
Meanwhile, \SystemName's geometric-mean speedup
increases from 1.089$\times$ to 1.129$\times$,
a relative improvement of 3.7\%. CITROEN improves
by 1.1\%, whereas Nevergrad decreases by 2.0\%.
These observations suggest that \SystemName
can exploit additional choices while retaining
a high concentration of IR-active pass types.
 In the expanded space,
\texttt{loop-simplify} and \texttt{lcssa}
have recorded IR-changing coverage of 87.1\%
and 71.0\% for \SystemName.
At the same time, passes already available in
the smaller space become active on more programs:
\texttt{gvn} increases from 45.2\% to 70.9\%,
and \texttt{early-cse} from 58.1\% to 77.4\%.
Thus, expansion changes the activity of existing
passes as well as introducing new transformations.
The pass knowledge and reanalysis
of the retained IR help identify transformations
suited to the current program state, allowing the
search to exploit a broader pass catalog.

\subsection{Ablation Study}
\label{sec:ablation}
Table~\ref{tab:ablation} evaluates three key components of
\SystemName. Each variant changes one component while
preserving the remaining workflow.
\emph{Flat Single-Agent Generation} replaces the Module-,
CGSCC-, Function-, and Loop-level agents with a single agent
that constructs the complete pipeline. This agent retains
the same structured context, Planner objective, and Pass
Knowledge Base. We match the total
LLM token budget between the flat and hierarchical
configurations for each program.
\emph{w/o Refinement Agent} disables post-synthesis
adjustments to pass order, repetition, and parameters.
\emph{w/o Optimization Guidance} feeds the previous round's
evaluation trace directly to the Planner, bypassing the
Optimization Guidance Agent's analysis and guidance generation.
Flat single-agent generation exhibits the largest performance
drop, reducing the geometric-mean speedup from 1.129$\times$
to 1.036$\times$ and increasing losses from four to twelve.
The hierarchical configuration therefore achieves a 9.0\%
higher geometric-mean speedup. This result favors
scope-specific generation under the evaluated settings
and is consistent with the benefit of organizing pass
decisions around LLVM's optimization scopes.
Removing the Refinement Agent reduces the speedup to
1.042$\times$, while removing Optimization Guidance yields
1.070$\times$. These variants respectively omit empirical
adjustment of promising candidates and the reuse of prior
search outcomes. Their lower performance supports combining
candidate refinement with guidance from successful,
regressive, and invalid trials.

\begin{table}[t]
\centering
\caption{Ablation results on 31 cBench programs, normalized to LLVM
\texttt{-O3}. Win, tie, and loss use thresholds $>1.005$,
$[0.995,1.005]$, and $<0.995$, respectively.}
\label{tab:ablation}
\vspace{-2mm}
\footnotesize
\setlength{\tabcolsep}{4.0pt}
\renewcommand{\arraystretch}{1.08}
\begin{tabular}{@{}lccccc@{}}
\toprule
\textbf{Configuration} &
\textbf{Geo. Mean} &
\textbf{Win} &
\textbf{Tie} &
\textbf{Loss} &
\textbf{Code Size} \\
\midrule
Flat Single-Agent Generation    & 1.036 & 18 & 1 & 12 & 1.103 \\
w/o Refinement Agent   & 1.042 & 18 & 2 & 11 & 1.057 \\
w/o Optimization Guidance         & 1.070 & 18 & 4 & 9  & 1.328 \\
\rowcolor{green!12}
\textbf{\SystemName}            &
\textbf{1.129} &
\textbf{25} &
2 &
\textbf{4} &
1.240 \\
\bottomrule
\end{tabular}
\vspace{-2mm}

\end{table}

\label{sec:ir_reanalysis}
\begin{table}[t]
    \centering
    \footnotesize
    \setlength{\tabcolsep}{5pt}
    \caption{Effect of the IR used for context construction on x86-64 cBench.
    Geometric-mean speedups and win/tie/loss (W/T/L) counts
    are relative to LLVM \texttt{-O3}.}
    \vspace{-2mm}
    \label{tab:ir_reanalysis}
    \begin{tabular}{lcc}
        \toprule
        \textbf{Analysis Input} &
        \textbf{Geo. Mean Speedup} &
        \textbf{W/T/L} \\
        \midrule
        Retained transformed IR
        & \textbf{1.129$\times$} & \textbf{25/2/4} \\
        Original input IR
        & 1.062$\times$ & 17/3/11 \\
        \bottomrule
        \vspace{-8mm}
    \end{tabular}
\end{table}

\begin{table*}[t]
\centering
\footnotesize
\caption{Pipeline validity and runtime performance of PKB/PVA
configurations on x86-64 cBench. Initial validity and
error rates are measured before validation. Final validity
is measured after validation and repair when PVA is enabled.
Geometric-mean speedups and win/tie/loss (W/T/L) counts are
relative to LLVM \texttt{-O3}.}
\vspace{-2mm}
\label{tab:pass-validation}
\setlength{\tabcolsep}{6pt}
\renewcommand{\arraystretch}{1.08}
\begin{tabular}{lcccccc}
\toprule
\textbf{Configuration} &
\multicolumn{4}{c}{\textbf{Pipeline Validity}} &
\multicolumn{2}{c}{\textbf{Runtime Performance}} \\
\cmidrule(lr){2-5}
\cmidrule(lr){6-7}
&
\textbf{Initial Valid (\%)} &
\textbf{Final Valid (\%)} &
\textbf{Pass-name Errors (\%)} &
\textbf{Structure Errors (\%)} &
\textbf{Geo. Mean Speedup} &
\textbf{W/T/L} \\
\midrule
w/o PKB, w/o PVA
& 49.0 & 49.0 & 19.4 & 31.6
& 1.012$\times$ & 15/1/15 \\
w/o PKB, with PVA
& 49.0 & 95.9 & 19.4 & 31.6
& 1.032$\times$ & 17/1/13 \\
with PKB, w/o PVA
& 88.6 & 88.6 & 5.2 & 6.2
& 1.068$\times$ & 17/5/9 \\
\rowcolor{green!12}
Full \SystemName
& \textbf{88.6} & \textbf{99.1}
& \textbf{5.2} & \textbf{6.2}
& \textbf{1.129$\times$} & \textbf{25/2/4} \\
\bottomrule
\vspace{-8mm}
\end{tabular}
\end{table*}

\subsection{Effect of Transformed-IR Reanalysis}
We compare two configurations of \SystemName{}:
\emph{Transformed IR} and \emph{Original IR}.
Both use the same number of optimization rounds,
search budget, and historical feedback mechanism.
The \emph{Transformed IR} configuration starts from
the original IR and, in subsequent rounds, reanalyzes
the best transformed IR obtained so far and applies
new pipeline fragments to it.
In contrast, the \emph{Original IR} configuration
always analyzes the original IR and applies candidate
pipelines to it, regardless of previous transformations. 
Table~\ref{tab:ir_reanalysis} reports the results on
31 x86-64 cBench programs. Using transformed IR improves
the geometric-mean speedup from 1.062$\times$ to
1.129$\times$.
Wins over LLVM \texttt{-O3} increase from 17 to 25.
These results suggest that reanalyzing and incrementally
optimizing the evolving IR helps \SystemName{} exploit
opportunities exposed by earlier transformations.

\vspace{-1mm}
\subsection{Effectiveness of PKB and PVA}
\label{sec:pass-validation}

We evaluate the Pass Knowledge Base (PKB) and Pipeline
Validation Agent (PVA) on x86-64
cBench. Table~\ref{tab:pass-validation} reports
pipeline validity and runtime performance relative to
LLVM \texttt{-O3}. Here, validity concerns supported pass
names and legal NPM structures. The validity is computed over all
465 generated candidate pipelines (31 programs $\times$ 5 rounds
$\times$ 3 candidates). Each candidate is repaired only once,
and candidates that still fail validation are rejected after
repair remain in the denominator as invalid. 
Enabling PKB increases initial pipeline validity from
49.0\% to 88.6\%.
Pass-name errors decrease from 19.4\% to 5.2\%, while
structural errors decrease from 31.6\% to 6.2\%.
PVA further increases final validity to 95.9\% without
PKB and to 99.1\% with PKB. These results support the
complementary roles of the two components: PKB supplies
compiler constraints during generation, while PVA addresses
remaining violations during validation and repair.
The full configuration achieves a 1.129$\times$
geometric-mean speedup, compared with 1.068$\times$
using PKB alone, 1.032$\times$ using PVA alone, and
1.012$\times$ with neither component. Moreover,
PVA alone achieves higher final validity than
PKB alone (95.9\% versus 88.6\%), but a lower speedup
(1.032$\times$ versus 1.068$\times$).

\begin{figure}[t]
    \centering
    \includegraphics[width=0.33\textwidth]{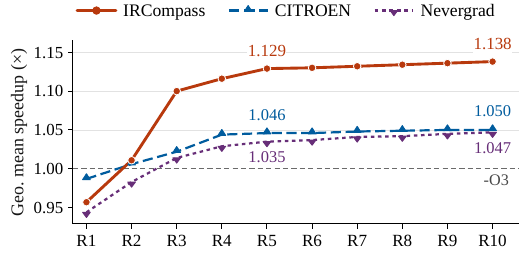}
    \vspace{-2mm}
   \caption{Search convergence on 31 x86-64 cBench programs.
    R1--R10 denote \SystemName{} optimization rounds, with
    both baselines evaluated at matching elapsed search times.
    R5 corresponds to the default tuning budget.}
    \vspace{-6mm}
    \label{fig:convergence}
\end{figure}
\

\vspace{-3mm}
\subsection{Search Convergence}
\label{sec:convergence}
To examine whether longer searches narrow the performance gap,
we extend \SystemName{} from five to ten optimization rounds
and proportionally increase the wall-clock budgets of CITROEN
and Nevergrad. All three methods use the same 148-pass search
space on 31 x86-64 cBench programs.
Figure~\ref{fig:convergence} reports the geometric-mean speedup
of the best pipelines found so far at matched time budgets.
\SystemName{} improves rapidly during the first five rounds,
reaching 1.129$\times$ over LLVM \texttt{-O3}, compared with
1.046$\times$ for CITROEN and 1.035$\times$ for Nevergrad.
Doubling the search budget increases these speedups to
1.138$\times$, 1.050$\times$, and 1.047$\times$, respectively.
Even with twice the original budget, neither baseline matches
the performance achieved by \SystemName{} in five rounds.
The first five rounds capture 93.5\% of the total improvement
over \texttt{-O3} achieved in ten rounds. The additional five
rounds yield only a 0.8\% relative improvement, supporting
our choice of five rounds as the default tuning budget.

\begin{table}[t]
    \centering
    \footnotesize
    \setlength{\tabcolsep}{5pt}
    \caption{Performance of \SystemName with different
    LLM backends. Geometric-mean speedups and W/T/L
    counts are relative to LLVM \texttt{-O3} on x86-64 cBench.}
    \label{tab:llm_backends}
    \begin{tabular}{lcc}
        \toprule
        \textbf{LLM Backend} &
        \textbf{Geo. Mean Speedup} &
        \textbf{W/T/L} \\
        \midrule
        GLM-5.2
        & \textbf{1.129$\times$} & \textbf{25/2/4} \\
        DeepSeek-v4.1-flash
        & 1.070$\times$ & 15/3/13 \\
  GPT-6.1-sol& 1.123x & 14/11/6\\
 Kimi-K3.1-Pro& 1.095x & 17/8/6\\
 Qwen-4-Max& 1.095x & 19/2/10\\
         \bottomrule
    \end{tabular}
    \vspace{-4mm}
\end{table}

\subsection{Generality across LLM Backends}
\label{sec:llm_backends}
Table~\ref{tab:llm_backends} compares five LLM backends
for \SystemName{} on 31 x86-64 cBench programs under
the same tuning protocol. All five achieved geometric-mean
speedups over LLVM \texttt{-O3}, ranging from
$1.070\times$ with DeepSeek-v4.1-flash~\cite{deepseek2026v41flash} to $1.129\times$
with GLM-5.2. GPT-6.1-sol~\cite{openai2026gpt61sol} achieved $1.123\times$, while
Kimi-K3.1-Pro~\cite{moonshot2026kimik31pro} and Qwen-4-Max~\cite{qwen2026qwen4max} both achieved $1.095\times$.
GLM-5.2 also recorded the most wins (25) and the fewest
losses (4). 

\subsection{Performance Across LLVM Versions}
\label{sec:llvm_versions}

To evaluate \SystemName{} on LLVM 19.1.7~\cite{llvm19} and LLVM 23.1.7~\cite{llvm23}, we update
the pass catalog to reflect the transformations available in each
release. Both versions retain the Module, CGSCC, Function, and Loop
scopes that the planner uses to organize pass selection. 
On x86-64 cBench, \SystemName{} achieves geometric-mean speedups of
1.129$\times$ on LLVM 17.0.6, 1.102$\times$ on LLVM 19.1.7, and
1.049$\times$ on LLVM 23.1.7, each relative to that release's
own \texttt{-O3} baseline. Across all three LLVM versions tested, \SystemName{}
consistently achieved geometric-mean speedups over
the corresponding \texttt{-O3} baselines.

\begin{figure}[t!]
	\begin{center}
		\includegraphics[width=0.42\textwidth]{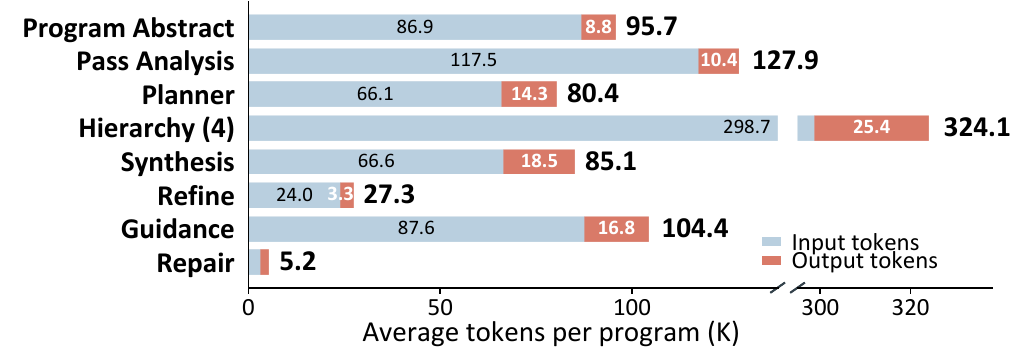}
	\end{center}
 	\vspace{-4mm}
	\caption{Average LLM token usage per program (K).}
	 \vspace{-4mm}
	\label{fig:cost}
\end{figure}

\subsection{LLM Usage and Tuning Cost in \SystemName}
\label{sec:cost}

Figure~\ref{fig:cost} reports the average LLM token usage per program by
agent. The Module, CGSCC, Function, and Loop agents together account
for the largest share, consuming 324.1K tokens per program. The Pass
Analysis and Optimization Guidance agents are the next largest
consumers: the former selects LLVM analyses for the current IR,
while the latter turns prior search outcomes into guidance for
subsequent rounds. The Refinement Agent uses 27.3K tokens per program
on average.  Moreover, the median memory use of \SystemName
during tuning is 207~MiB and the maximum is 1.6~GiB on x86-64, excluding
memory used by the LLM provider for inference.
Table~\ref{tab:tuning_time} summarizes the cost of the full
five-round search. Median tuning time was 23.3 minutes per program.
LLM inference accounted for 81.0\% of elapsed time. The mean
inference charge of \$1.1031 per program is incurred during offline
tuning. Once selected, the pipeline can be reused without further
LLM calls, allowing this cost to be amortized across repeated
executions.

\begin{table}[t]
\centering
\caption{Breakdown of elapsed time during the five-round search.}
\vspace{-2mm}
\label{tab:tuning_time}
\footnotesize
\begin{tabular}{@{}lr@{}}
\toprule
\textbf{Stage} & \textbf{Share of tuning time} \\
\midrule
LLM inference                 & 81.0\% \\
Target execution              & 12.4\% \\
Candidate compilation         &  2.2\% \\
Others &  4.4\% \\
\bottomrule
\vspace{-7mm}
\end{tabular}
\end{table}

\subsection{Runtime and Search Variability}
\label{sec:timing_robustness}

\cparagraph{Runtime variability.}
After pipeline selection, we collect fresh timing samples
on the same inputs used during tuning. We do not measure
speedup on held-out inputs. For each program, we alternate
the selected and \texttt{-O3} binaries, with five warm-up
runs per binary followed by 20 timed pairs. We compute
speedup as the ratio of their mean runtimes, yielding a
geometric-mean speedup of $1.129\times$ on cBench.
Using 2,000 paired bootstrap resamples within each program,
we estimate a variance of $1.8\times10^{-6}$, a standard
deviation of 0.0013, and a 95\% confidence interval of
$[1.126, 1.132]$. This interval quantifies timing
uncertainty for fixed pipelines and inputs.

\cparagraph{Search variability.}
We independently repeated the original search twice on
31 x86-64 cBench programs under identical tuning budgets.
The original experiment achieved a geometric-mean speedup
of $1.129\times$ over LLVM \texttt{-O3}, while the two
additional searches achieved $1.093\times$ and
$1.102\times$. Across the three searches, the median
within-program difference between the best and worst
speedups was 5.7 percentage points. All three searches
consistently outperformed \texttt{-O3} in aggregate.

\begin{table}[t]
\centering
\caption{Optimization trace on \textsc{Pathfinder}. Cycle speedup is normalized
to LLVM \texttt{-O3}.}
\vspace{-2mm}
\label{tab:pathfinder_trace}
\scriptsize
\setlength{\tabcolsep}{2.2pt}
\renewcommand{\arraystretch}{1.10}
\begin{tabular}{@{}c p{0.62\columnwidth}r c }
\toprule
\textbf{R} &
\textbf{Cross-Hierarchy Decision} &
\textbf{Cycles} &
\textbf{Speedup} \\
\midrule

R1 &
CGSCC-level attribute inference and inlining, followed by
Function-level scalar and CFG cleanup &
7.202B &
0.794$\times$ \\

R2 &
Loop canonicalization, rotation, and controlled unrolling on the
transformed IR &
6.274B &
0.911$\times$ \\

R3 &
Function-level scalar and memory canonicalization of the transformed
loop bodies &
5.993B &
0.954$\times$ \\

R4 &
Second interprocedural propagation and inlining stage, followed by loop
and scalar refinement &
5.462B &
1.046$\times$ \\

R5 &
Induction-variable simplification, loop strength reduction, and
immediate cleanup &
5.037B &
\textbf{1.135$\times$} \\

\bottomrule
\end{tabular}
\vspace{-4mm}

\end{table}

\begin{figure}[t!]
	\begin{center}
		\includegraphics[width=0.45\textwidth]{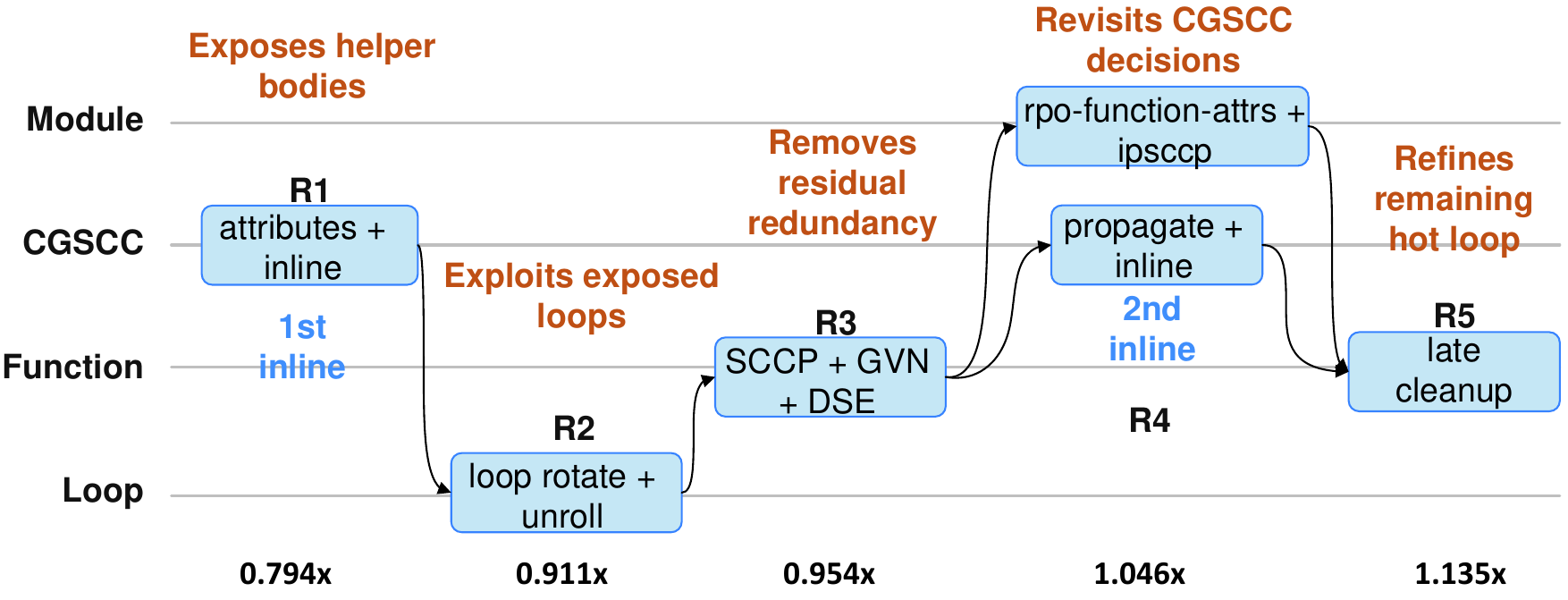}
	\end{center}
 	\vspace{-4mm}
	\caption{Hierarchy-aware optimization trace of \SystemName on \textsc{Pathfinder}. Each box shows the dominant transformation selected at its LLVM NPM scope, while arrows indicate how opportunities exposed at one scope motivate decisions at another. }
	 \vspace{-5mm}
	\label{fig:pathtrace}
\end{figure}

\subsection{Case Study: Optimization Trace on \textsc{Pathfinder}}
\label{sec:pathfinder_trace}

We examine the five-round trace of \SystemName to show
how pass decisions adapt to the evolving IR. The empty
pipeline requires 9.932 billion cycles, relative to
5.715 billion cycles for LLVM \texttt{-O3}.
Table~\ref{tab:pathfinder_trace} and
Figure~\ref{fig:pathtrace} summarize results
and optimization across LLVM scopes.
In the first three rounds, inlining exposes helper
bodies, loop transformations operate on loops in the
traversal code, and scalar and memory passes simplify the
resulting IR. In R4, \SystemName revisits the CGSCC and
Function levels for attribute propagation,
inlining, and cleanup after earlier transformations have
reshaped the IR. The resulting
\emph{inline--loop--inline} pattern illustrates how
previously explored scopes can become relevant again
as the program changes.
Measured outcomes guide refinement. Candidates with
more aggressive inlining or an LICM-centered late-loop
stage regress and are not retained. R5 selects
induction-variable simplification and loop strength
reduction, reaching 5.037 billion cycles, corresponding
to a 1.135$\times$ cycle-based speedup over \texttt{-O3}.
This trace illustrates how cross-scope composition,
updated IR analyses, and feedback from successful and
regressive trials guide pipeline refinements.

\section{Related Work}
\label{sec:related}

\cparagraph{Iterative compilation and compiler autotuning.}
Compiler phase ordering and pass selection have long been studied through iterative compilation, empirical autotuning, evolutionary search, and reinforcement learning~\cite{park2022srtuner,wang2022automating,zhao2025leveraging}. 
These methods demonstrate that program-specific pass pipelines can outperform fixed optimization levels such as \texttt{-O3}~\cite{zhu2025pdcat,pan2025towards,ansel2014opentuner}. 
Recent compiler autotuning frameworks further expose compiler optimization as a search problem over pass sequences, optimization configurations ,and target platforms~\cite{huang2019autophase,cummins2022compilergym,zhao2025leveraging,bennet2021nevergrad,abram2026cross}. 
However, these methods typically treat candidate pipelines as search points and rely on repeated compile-and-run feedback to discover useful configurations. 
As a result, they have limited ability to explain why a pipeline works, avoid previously failed transformations, or construct candidates using compiler-structured reasoning over IR, pass dependencies, and target-hardware behavior.

\cparagraph{Learning-based compiler optimization.}
Learning-based approaches use program features, embeddings, or reinforcement learning to predict optimization decisions, including pass selection, phase ordering, inlining, vectorization, and device-specific tuning~\cite{fursin2011milepost, lee2010openmpc, huang2019autophase,trofin2021mlgo,wang2022automating,zheng2025vectrans,ashouri2016cobayn,ashouri2017micomp,mammadli2020static,jain2022poset,cummins2021programl,liang2023learning}. 
These methods reduce the cost of exhaustive search, but often require substantial training data and may generalize poorly across programs, compilers, and hardware platforms~\cite{cereda2020collaborative, lin2025awarecompiler,deng2025compilerdream}. 
More importantly, many learned approaches predict optimization choices without explicitly synthesizing legal LLVM New Pass Manager pipelines under hierarchy, nesting, dependency, and parameter constraints~\cite{llvm_npm}. 
\SystemName differs by embedding reasoning and prediction inside a compiler-constrained synthesis loop.

\cparagraph{LLM-Based Compiler Tuning.}
LLM Compiler~\cite{cummins2025llm},
Compiler-R1~\cite{pan2026compiler}, and
AwareCompiler~\cite{lin2025awarecompiler} use specialized
training for pass optimization, while Grubisic
et al.~\cite{grubisic2024feedback} study refinement through
compiler feedback. ComPilot~\cite{merouani2025agentic} uses legality and timing feedback
to refine loop schedules, while Reasoning Compiler~\cite{tangreasoning}
uses program state and performance feedback to propose transformations
within a Monte Carlo tree search for model serving. ECCO~\cite{pan2026ecco} trains an LLM
strategist to guide genetic search using transformation
evidence, evaluating LLVM 10 pipelines through
\texttt{llvm-mca} cycle estimates rather than measured
binary runtime. AutoPass~\cite{li2026autopass} prioritizes functions for tuning and
uses LLVM optimization remarks and measured runtime to refine an
initial \texttt{-O3} pass pipeline.
Outside LLM-based tuning, Pan et al.~\cite{pan2025synergy}
use an NPM grammar to construct valid nested pipelines.
Their genetic search relies on an offline pass-synergy
graph mined from instruction-count changes on training
programs. Applying this prior under different compiler
settings or optimization objectives requires reassessing
its suitability.
\SystemName focuses on using analyses of the retained
transformed IR and measured runtime to revise NPM scope
priorities, pass choices, and parameters across rounds.
It uses general-purpose LLMs without task-specific
training, supporting different LLM backends and target
platforms through target-specific compiler context and
runtime measurements.
CompilerGPT~\cite{pirkelbauer2026compilergpt} rewrites source code,
while IntOpt~\cite{qiu2026intopt} uses compiler analyses to guide IR
rewriting. Mikek et al.~\cite{mikek2026agentic} coordinate agents that
rewrite C source, LLVM IR, and x86 assembly, while
Magellan~\cite{chen2026magellan} evolves decision rules inside compiler
passes. These approaches extend beyond our search over pipelines of
existing LLVM passes.

\section{Conclusion}
\label{sec:conclusion}

We have presented \SystemName, a hierarchical multi-agent
framework for LLVM pass-pipeline synthesis without
task-specific LLM training. It combines program-specific
compiler analyses and pass knowledge to guide synthesis
across NPM scopes. By reanalyzing the retained transformed
IR and incorporating measured outcomes, \SystemName
revises pass choices and revisits scopes as optimization
opportunities change. Across 70 programs from four
benchmark suites, it achieves geometric-mean speedups
of 1.091$\times$ on x86-64 and 1.085$\times$ on ARM64
over LLVM \texttt{-O3}, the highest among the evaluated
methods.

\section{Discussion and Future Work}
\label{sec:discussion}

\cparagraph{Adaptation across LLVM Versions.}
The Pass Knowledge Base supports adaptation across LLVM
versions using the NPM through incremental updates.
Each pass entry includes version metadata, allowing
retrieval to select passes supported by the target LLVM
version. The PKB can be updated
incrementally from release differences, adding newly
available passes
and revising entries when pass names, semantics, parameters,
scopes, or dependencies change. 
This enables compiler knowledge to evolve without LLM
retraining, while generated pipelines remain subject to
validation under the selected LLVM version.

\cparagraph{Optimization Cost.}
\SystemName performs offline tuning in the cloud.
The selected pipeline is used to compile the deployed
binary, which requires no LLM interaction during execution.
Cloud inference, compilation, and performance evaluation
still incur tuning time and resource costs that should
be weighed against subsequent runtime savings.
Future work will explore adaptive stopping, candidate
allocation, and reuse of optimization experience to
reduce these costs. Reporting end-to-end tuning time,
monetary cost, and break-even execution counts will
help assess the practical value of cloud-based tuning.

\bibliographystyle{IEEEtran}
    	\bibliography{refs}

\end{document}